# REGULATING PRIVACY-ENHANCING CRYPTO-ASSETS: A SELECTIVE TRANSPARENCY MODEL

*Mahremiyeti Güçlendiren Kripto Varlıkların Düzenlenmesi: Seçici Şeffaflık Modeli*

**A. J. SANTOS**[*]

## ABSTRACT

The legal status of privacy-enhancing crypto-assets under European Union financial law remains unresolved. The uncertainty mainly revolves around two provisions. Article 76(3) of the Markets in Crypto-Assets Regulation (“MiCAR”) relates to a crypto-asset service provider’s ability to identify holders and their transaction history. Article 79(1) of the Anti-Money Laundering Regulation (“AMLR”) prohibits obliged entities from keeping anonymous crypto-asset accounts or any account that otherwise allows anonymisation or obfuscation, including through anonymity-enhancing coins. Using the Court of Justice of the European Union’s interpretive approach, this article argues that Article 76(3) requires observability within the intermediary-customer relationship and that Article 79(1) does not prohibit privacy-enhancing crypto-assets outright. The article develops selective transparency, where transaction data remain shielded from public view while authorised parties retain auditable access to customer-linked wallet activity through controlled disclosure mechanisms. Where such observability is feasible, requiring public traceability would conflict with the requirements of necessity and proportionality applicable to limitations on the rights to private life and communications, and data protection under Articles 7 and 8 of the Charter of Fundamental Rights.

[*] Assistant Professor, Ankara Yıldırım Beyazıt University Faculty of Law Private International Law Department, Ankara, Türkiye, E-mail: ajsantos@aybu.edu.tr, ORCID: https://orcid.org/0009-0002-9364-2717, ROR ID: https://ror.org/05ryemn72.

# ÖZ

Mahremiyeti güçlendiren kripto varlıkların Avrupa Birliği finans hukuku kapsamındaki hukuki statüsü belirsizliğini korumaktadır. Bu belirsizlik esas olarak iki hüküm etrafında yoğunlaşmaktadır. Kripto Varlık Piyasaları Tüzüğü’nün (“MiCAR”) 76. maddesinin 3. fıkrası, bir kripto varlık hizmet sağlayıcısının hamilleri ve bunların işlem geçmişini tespit edebilme kabiliyetine ilişkindir. Kara Para Aklamayla Mücadele Tüzüğü'nün (“AMLR”) 79. maddesinin 1. fıkrası ise, yükümlü kuruluşların anonim kripto varlık hesapları ya da anonimliği güçlendiren kripto paralar aracılığıyla olanlar da dâhil olmak üzere başka herhangi bir biçimde anonimleştirmeye veya gizlemeye olanak tanıyan hesaplar tutmasını yasaklamaktadır. Bu makale, Avrupa Birliği Adalet Divanı'nın yorum yaklaşımından hareketle, MiCAR’ın 76. maddesinin 3. fıkrasının aracı–müşteri ilişkisi içinde gözlemlenebilirliği gerektirdiğini; AMLR’nin 79. maddesinin 1. fıkrasının ise mahremiyeti güçlendiren kripto varlıkları kategorik olarak yasaklamadığını ileri sürmektedir. Makale, seçici şeffaflık olarak adlandırdığı bir yaklaşım geliştirmektedir; bu yaklaşımda işlem verileri kamuya açık görünürlükten korunurken, yetkili taraflar kontrollü ifşa mekanizmaları aracılığıyla müşteriyle ilişkilendirilen cüzdan faaliyetlerine denetlenebilir erişimini sürdürmektedir. Böyle bir gözlemlenebilirliğin sağlanabildiği hâllerde, kamuya açık izlenebilirliğin zorunlu kılınması; Temel Haklar Şartı'nın 7. ve 8. maddelerinde güvence altına alınan özel hayat ve haberleşme hakları ile kişisel verilerin korunması hakkına getirilen sınırlamalara uygulanan gereklilik ve ölçülülük şartlarıyla bağdaşmayacaktır.

# INTRODUCTION

In 2024 and 2025, several major crypto-asset exchanges restricted or delisted privacy-enhancing crypto-assets, citing evolving regulatory requirements and compliance concerns[1]. These actions underscore the need to clarify the regulatory treatment of such assets. A key unresolved issue concerns the interpretation of Article 76(3) of the European Union’s (“Union”) Markets in Crypto-Assets Regulation (“MiCAR”)[2] and Article 79(1) of the Anti-Money Laundering Regulation (“AMLR”)[3], neither of which has been interpreted by a competent authority or a court.

The interpretive question under Article 76(3) MiCAR concerns the level of identifiability required in a crypto-asset’s transaction history before a crypto-asset service provider (“CASP”) may admit it to a trading platform. Two competing interpretations of the phrase “transaction history” have emerged: one demands public traceability, while the other requires observability at the CASP-customer level. This article uses “traceability” to refer to the public reconstructibility of transactions that reveal the provenance of assets, while “observability” describes a CASP’s ability to identify customers and monitor transaction activity linked to their wallets.

Article 79(1) AMLR introduces a different ambiguity. The provision prohibits CASPs from keeping crypto-asset accounts that enable the anonymisation or obfuscation of transactions, “including through anonymity-enhancing coins.” This clause may be interpreted broadly as a general ban on all privacy-enhancing crypto-assets. Alternatively, it may be read more narrowly as a specific prohibition on CASPs from handling anonymous

---

[1] Scott Chipolina, “Binance Delisting Sparks Privacy Concerns,” *Financial Times*, February 9, 2024, https://www.ft.com/content/971ac694-f250-412c-9fe0-f956378a751a; Kraken, “Support for Monero (XMR) in Europe,” Kraken Support, March 31, 2025, https://support.kraken.com/articles/support-for-monero-xmr-in-europe.

[2] Regulation 2023/1114 of the European Parliament and of the Council of 31 May 2023 on Markets in Crypto-Assets, and Amending Regulations (EU) No 1093/2010 and (EU) No 1095/2010 and Directives 2013/36/EU and (EU) 2019/1937, 2023 O.J. (L 150) 40 [hereinafter MiCAR].

[3] Regulation 2024/1624 of the European Parliament and of the Council of 31 May 2024 on the Prevention of the Use of the Financial System for the Purposes of Money Laundering or Terrorist Financing, 2024 O.J. (L 2024/1624) [hereinafter AMLR].

crypto-asset accounts or account structures that provide anonymisation as a service.

Goodell and Aste describe the choice between full surveillance and complete opacity as a false dichotomy[4]. They propose two models for reconciling privacy with regulatory compliance. The first, more pertinent to this article, calls for institutionally supported privacy-enhancing crypto-assets[5]. Under this model, transactions involving legal entities would pass through regulated intermediaries, while individuals retain the ability to hold and transfer crypto-assets privately. Institutions would manage oversight and compliance. This article contends that this model is not only compatible with MiCAR and AMLR but also preferable within the broader Union law context, as it channels compliance through the Union’s existing intermediary-centric governance architecture.

Azgad-Tromer, Garcia, and Tromer also argue that the apparent conflict between privacy and compliance can be resolved through technological innovation[6]. However, their solution differs from that of Goodell and Aste. They propose embedding compliance directly in the blockchain’s consensus layer, ensuring that compliance is enforced on-chain, while sensitive data remain accessible only to authorised parties *via* a disclosure mechanism[7]. This article maintains that such on-chain enforcement goes beyond what MiCAR and AMLR require.

Pocher examines the traceability issue through the Travel Rule lens, focusing specifically on how originator and beneficiary information enables intermediaries and competent authorities to identify parties and the circumstances in which enhanced due diligence is required[8]. She identifies significant implementation difficulties with the collection and reliable verification of information concerning self-hosted wallets, the interoperability of compliance systems, and the protection of personal data. In discussing Recital 69 of the Transfer of Funds Regulation (“TFR”)[9], Pocher highlights that “products, transactions, or technologies designed to enhance anonymity, including privacy wallets, mixers, or tumblers” could pose high-risk factors for money laundering (“ML”), terrorist financing (“TF”), and other criminal activities[10]. Pocher observes that the regulatory approach to anonymity is similar to how physical cash and bearer instruments are subject to elevated monitoring and restrictive rules[11]. Her analysis underlines that intermediary-based oversight depends on effective information sharing frameworks and appropriate safeguards.

---

[4] Geoff Goodell and Tomaso Aste, “Can Cryptocurrencies Preserve Privacy and Comply with Regulations?,” *Frontiers in Blockchain* 2 (2019): 1, article 4, https://doi.org/10.3389/fbloc.2019.00004.

[5] Goodell and Aste, “Can Cryptocurrencies Preserve Privacy?,” 7, sec. 3.1.

[6] Shlomit Azgad-Tromer et al., “The Case for On-Chain Privacy and Compliance,” *Stanford Journal of Blockchain Law & Policy* 6 (2023): 268, https://stanford-jblp.pubpub.org/pub/onchain-privacy-compliance.

[7] Azgad-Tromer et al., “Case for On-Chain Privacy and Compliance,” 289–96, sec. 4.

[8] Nadia Pocher, “Traceability of Crypto-Asset Transfers Under the New EU AML/CFT Regime: The Crypto Travel Rule Between Challenges and Open Issues,” in *A Research Agenda for Financial Law and Regulation*, ed. Joseph Lee and Aline Darbellay (Edward Elgar Publishing, 2025), 204–8, 210–11, https://doi.org/10.4337/

In another work, Pocher highlights the use of Project Stella’s auditability framework to examine how confidentiality can be preserved while authorised parties access transaction information in defined circumstances and for specified purposes[12]. She argues that confidentiality and auditability, like privacy and transparency, do not have a zero-sum relationship; the appropriate trade-offs depend on the objectives pursued.

Building on existing literature, this article makes two doctrinal contributions. First, it offers a systematic interpretation of Article 76(3) MiCAR, contending that the provision requires observability at the intermediary level within the customer relationship. Second, it offers an interpretive reading of Article 79(1) AMLR, asserting that the provision targets CASPs that fail to meet their obligations regarding customer identification and adequate transaction monitoring.

The article comprises of six sections. Sections I–III analyse Article 76(3) MiCAR, Article 79(1) AMLR, and their interaction. Sections IV and V present

---

9781803929996.00017.

[9] Regulation 2023/1113 of the European Parliament and of the Council of 31 May 2023 on Information Accompanying Transfers of Funds and Certain Crypto-Assets and Amending Directive (EU) 2015/849, 2023 O.J. (L 150) 1 [hereinafter TFR].

[10] Pocher, “Traceability of Crypto-Asset Transfers,” 210.

[11] Pocher, “Traceability of Crypto-Asset Transfers,” 212.

[12] Nadia Pocher, “Obfuscation and Traceability,” in *Crypto-Asset Ecosystems and the EU Anti-Money Laundering Framework: Law and Technology Perspectives* (Springer, 2025), 106, 128, https://doi.org/10.1007/978-3-031-94698-1_4.

the selective transparency model, applying Project Stella’s auditability framework to Zcash and Monero. Section VI resolves the remaining uncertainties in Article 76(3) MiCAR by offering a rights-based interpretation grounded in Articles 7 and 8 of the Union’s Charter of Fundamental Rights (the “Charter”)[13].

## I. THE LEGAL FRAMEWORK

Hughes’s statement that “privacy is the power to selectively reveal oneself to the world” captures a design principle shared by many privacy-enhancing crypto-assets[14]. Transactional activity may remain concealed from the public while being disclosed to authorised parties under defined conditions. This structure parallels conventional finance, where a customer’s bank account activity is not publicly accessible but may be obtained by regulated institutions and competent authorities through established legal and supervisory procedures.

Many privacy-enhancing cryptographic assets incorporate this principle at the protocol level, enabling users to provide wallet-level transaction data to authorised parties *via* cryptographic credentials. The resulting framework limits public visibility while enabling authorised, permissioned monitoring of transactions. However, whether such user-mediated disclosure complies with Union financial law remains an open question.

The relevant provisions are set out in MiCAR, AMLR, and TFR. MiCAR addresses anonymity in Article 76(3), which regulates the admission of assets to trading platforms. The AMLR includes definitional provisions, including one that references a definition set out in the TFR, and contains a prohibition under Article 79(1).

Article 76(3) MiCAR provides:

The operating rules of the trading platform for crypto-assets shall prevent the admission to trading of crypto-assets that have an inbuilt anonymisation function unless the holders of those crypto-assets and their transaction history can be identified by the crypto-asset service providers operating a trading platform for crypto-assets.

[13] Charter of Fundamental Rights of the European Union, 2012 O.J. (C 326) 391 [hereinafter Charter].

[14] Eric Hughes, “A Cypherpunk’s Manifesto,” March 9, 1993, https://www.activism.net/cypherpunk/manifesto.html.

Article 2(1), point (24) AMLR defines:

‘crypto-asset account’ means a crypto-asset account as defined in Article 3, point (19), of Regulation (EU) 2023/1113;

Article 3, point (19) TFR defines:

‘crypto-asset account’ means an account held by a crypto-asset service provider in the name of one or more natural or legal persons and that can be used for the execution of transfers of crypto-assets;

Article 2(1), point (25) AMLR defines:

‘anonymity-enhancing coins’ means crypto-assets that have built-in features designed to make crypto-asset transfer information anonymous, either systematically or optionally;

Article 79(1) AMLR further provides:

Credit institutions, financial institutions and crypto-asset service providers shall be prohibited from keeping anonymous bank and payment accounts, anonymous passbooks, anonymous safe-deposit boxes or anonymous crypto-asset accounts as well as any account otherwise allowing for the anonymisation of the customer account holder or the anonymisation or increased obfuscation of transactions, including through anonymity-enhancing coins.

## II. INTERPRETING ARTICLE 76(3) MICAR

Roussos observes that the operating rules in Article 76(3) MiCAR are not self-enforcing and that CASPs must develop operational measures under Article 76(2)[15]. He also questions CASPs’ technical capacity to implement the rule and notes that “quite some space for interpretation” remains regarding both the presence of an inbuilt anonymisation function and the retrievability of a holder’s transaction history[16].

[15] Manos Roussos, “Anti-Money Laundering in the Crypto-Market: Will the MiCA Regulation Effectively Support the European AML/CFT Objectives?,” *Law and Financial Markets Review* 19, no. 1 (2026): 21, sec. 3.2.2, https://doi.org/10.1080/17521440.2026.2626875.

This uncertainty is exacerbated by a lack of detailed guidance. The European Banking Authority (“EBA”) and the European Securities and Markets Authority (“ESMA”) have not issued regulatory technical standards (“RTS”) or implementing technical standards that define an “in-built anonymisation function” or establish criteria for determining ‘how’ a trading-platform operator can identify the holders of a crypto-asset and its transaction history. The only Level 2 measure that expressly refers to such a function is the MiCAR record-keeping RTS[17]. It requires a CASP operating a trading platform to retain “records of cases where crypto-assets have an in-built anonymisation function.” The RTS does not prescribe how the function is to be identified, how traceability is to be tested, or how holders and transaction histories are to be linked.

Notably, the EBA’s guidelines on customer due diligence and the factors credit and financial institutions should consider when assessing the ML/TF risk associated with individual business relationships and occasional transactions (“ML/TF Risk Factors Guidelines”) took effect on the same date as MiCAR[18]. The EBA ML/TF Risk Factors Guidelines distinguish between “privacy-enhancing” and “anonymity-enhancing” features, treating the latter as potentially higher risk. The EBA identified products that facilitate anonymity, particularly mixers or tumblers, obfuscated ledger technology, ring signatures, stealth addresses, ring confidential transactions, atomic swaps, non-interactive zero-knowledge proofs, and transfers to or from platforms that obfuscate transactions. However, the guidance is a risk assessment instrument. It neither defines the term “in-built anonymisation function” in Article 76(3) MiCAR nor provides a methodology for monitoring transaction histories.

[16] Roussos, “Anti-Money Laundering in the Crypto-Market,” 21, sec. 3.2.2.

[17] Commission Delegated Regulation 2025/1140 of 27 February 2025 Supplementing Regulation (EU) 2023/1114 of the European Parliament and of the Council with Regard to Regulatory Technical Standards Specifying Records to Be Kept of All Crypto-Asset Services, Activities, Orders and Transactions Undertaken, 2025 O.J. (L 2025/1140).

[18] European Banking Authority, *Final Report: Guidelines Amending Guidelines EBA/2021/02 on Customer Due Diligence and the Factors Credit and Financial Institutions Should Consider When Assessing the Money Laundering and Terrorist Financing Risk Associated with Individual Business Relationships and Occasional Transactions* (‘The ML/TF Risk Factors Guidelines’) (EBA/GL/2024/01, 16 January 2024), 8, 45–46.

Drawing on the excerpts set out in Section I, the meaning of Article 76(3) MiCAR must be ascertained through a textual, contextual, and teleological approach. The CJEU has emphasised that, where a term of Union law is not defined, its meaning and scope must be determined by reference to its usual meaning in everyday language, while taking into account the context in which it is used and the objectives pursued by the rules of which it forms part[19].

## A. ARTICLE 76(3) MICAR AS AN ADMISSION RULE

Textually, the conjunctive phrase “unless the holders of those crypto-assets and their transaction history can be identified” makes Article 76(3) MiCAR a conditional admission rule: an “inbuilt anonymisation” function does not, by itself, preclude admission where the trading platform operator has the technical capability to identify both the holders and their transaction history. Accordingly, Article 76(3) MiCAR is an *ex ante* admission rule that regulates trading in a certain class of crypto-assets with an inbuilt anonymisation function, while identifying a holder and monitoring that holder’s transaction history are separate obligations applied at the customer level after such assets have been admitted to trading.

This interpretation is reinforced by the wording of Article 76(2) MiCAR. Before admitting a crypto-asset to trading, the CASP should ensure that crypto-assets comply with the operating rules and must assess the reliability of the technical solutions employed, taking into account, among other matters, the issuer’s experience, track record, and reputation, as well as those of its development team. The suitability assessment is directed to characteristics of the crypto-asset and its underlying protocol. The relevant distinction at the admission stage is between protocols that incorporate disclosure mechanisms capable of enabling holders and their transaction history to be identified, and protocols that provide no such capability.

[19] Case C-285/12, *Aboubacar Diakité v. Commissaire général aux réfugiés et aux apatrides*, EU:C:2014:39, para. 27; Case C-201/13, *Johan Deckmyn and Vrijheidsfonds VZW v. Helena Vandersteen and Others*, EU:C:2014:2132, para. 19; Case C-222/14, *Konstantinos Maïstrellis v. Ypourgos Dikaiosynis, Diafaneias kai Anthropinon Dikaiomaton*, EU:C:2015:473, para. 30.

At admission, Article 76(3) MiCAR requires the protocol to provide an adequate disclosure capability. After admission, contractual terms may require customers to use that capability and may sanction refusal through restrictions, suspension, or termination. Such terms enforce cooperation but cannot create technical access that the protocol lacks. Sections IV and V further explore this distinction.

## B. IDENTIFY HOLDERS OF CRYPTO-ASSETS

The identification of holders is achieved through customer due diligence (“CDD”) procedures. Article 20(1), points (a) and (b), AMLR requires obliged entities to identify customers and verify their identities, as well as to identify beneficial owners and understand the ownership and control structure of customers. Article 22 AMLR sets out the means of identification and verification of customer information, including the collection of names, place and date of birth, national identification numbers, and residential addresses[20]. Under Article 23 AMLR, identity verification must take place when the business relationship is established or when carrying out an occasional transaction. Under Article 21(1) AMLR, if an obliged entity is unable to comply with the CDD requirements, they must refrain from carrying out transactions or establishing a business relationship.

Given the identification information that trading platform operators must collect and verify when onboarding customers as part of their anti-money laundering (“AML”) and combating the financing of terrorism (“CFT”) risk management process, identifying holders is relatively straightforward. The more challenging aspect of Article 76(3) MiCAR is the requirement for the operator to identify the holder’s transaction history.

## C. IDENTIFY THEIR TRANSACTION HISTORY

The phrase “transaction history” requires some capacity to identify transactions associated with the holder. However, Article 76(3) MiCAR does not specify the extent, scope, or publicity of that identification. As such, the phrase admits at least three possible interpretations. The ‘broad’ reading requires complete ledger-wide traceability of all transactions. The ‘moderate’ interpretation requires the public traceability of customer-linked transactions. By contrast, the ‘narrow’ understanding requires transactions linked to an identified customer to remain not publicly accessible while being capable of reconstruction and verification by the CASP through controlled disclosure.

[20] AMLR, Article 20(1), points (a)–(b), and Article 22, in particular paragraphs (6)–(7).

The broad reading is the least plausible of the three. MiCAR forms part of the Union’s financial services regulatory framework and contributes to the Union’s AML/CFT objectives[21]. Trading platform operators are required to comply with applicable AML/CFT obligations and to act as “regulatory gatekeepers” responsible for safeguarding the integrity of the financial system[22]. However, this role does not make them public authorities with general investigatory powers.

Their obligations are instead governed by the intermediary-customer relationship. Obliged entities must identify and verify customers, conduct ongoing monitoring of customer transactions, and apply risk-based measures in a proportionate manner[23]. Within this relationship, know your customer data are combined with transactional and behavioural information to assess risk and detect suspicious activity. Requiring the reconstruction of a crypto-asset’s complete historical provenance would extend these obligations well beyond their established regulatory purpose.

The wording of Article 76(3) MiCAR supports this conclusion. The provision refers to “holders” and “their” transaction history. The possessive pronoun “their” links the relevant transaction history to the identified holder. It does not naturally denote the reconstruction of every historical transaction ever associated with a crypto-asset, irrespective of any nexus to the holder. Consequently, the broad reading is inconsistent with both the wording of Article 76(3) MiCAR and the relationship-based structure of the Union’s AML/CFT framework.

With the broad reading excluded, the remaining question is whether access to transaction histories must be public (the “moderate” reading) or may be permissioned (the “narrow” reading). A proponent of the moderate reading could argue that transaction history identification entails independent auditability and that traceability offers the most reliable means for CASPs and competent authorities to reconstruct customer transactions. Public traceability undoubtedly facilitates verification on transparent ledgers. However, auditability does not necessarily require public visibility. For privacy-enhancing crypto-assets, auditability may be achieved through controlled disclosure mechanisms that enable authorised parties to reconstruct and verify relevant transactions without exposing data to the public at large.

[21] MiCAR, recital 16.

[22] AMLR, recital 8.

[23] AMLR, recital 27.

Kokorin argues that transaction history identification for privacy-enhancing crypto-assets may be technically impracticable and that Article 76(3) MiCAR’s condition is therefore unlikely to be met in practice[24]. Cautious listing policies lend some support to that concern, but risk-avoidant market behaviour is not an authoritative interpretation of Article 76(3) MiCAR.

A textual reading of Article 76(3) MiCAR indicates that the relevant transaction history must be identified “by the crypto-asset service providers operating a trading platform for crypto-assets.” The obligation applies to the CASP, not to the public. Nothing in the provision explicitly requires transaction histories to be publicly accessible, publicly verifiable, or continuously visible on the ledger. Had the Union legislature intended to impose such a burden, it could have done so expressly. Instead, the provision obliges the CASP to identify the relevant transaction history of its customers.

Another issue concerns the temporal meaning of transaction history. Usually, ‘history’ denotes a record of what has already occurred. The requirement for transaction history identification could be met if the CASP is able to reconstruct transactions a holder has already completed. However, the provision cannot be read in isolation. CASPs function as gatekeepers and should admit only crypto-assets amenable to AML/CFT monitoring.

Under Article 26 AMLR, CASPs must monitor customers’ transactions throughout the course of a business relationship, including the origin and destination of funds. Recital 72 AMLR provides that transaction monitoring should be risk-based and proportionate, meaning that not every transaction must be examined individually. Compliance turns on the continuing availability of reliable customer-linked transaction information.

[24] Ilya Kokorin, “The Anatomy of Crypto Failures and Investor Protection Under MiCAR,” *Capital Markets Law Journal* 18, no. 4 (2023): 512, https://doi.org/10.1093/cmlj/kmad019.

Both the moderate and narrow interpretations are plausible. They diverge on how to identify holders and transaction histories: either through continuous public traceability or through controlled disclosure. The text of Article 76(3) does not definitively resolve the appropriate approach.

To address this, Sections IV and V first set out the technological basis for the narrow reading, and Section VI then considers the interpretive question in light of the Charter. If controlled disclosure is technically sufficient for effective supervision, the moderate reading’s requirement of continuous public traceability would impose an unnecessary interference with privacy rights.

## III. INTERPRETING ARTICLE 79(1) AMLR

Turning to Article 79(1) AMLR, the provision comprises three elements that require interpretation: “anonymous crypto-asset accounts” (Section III.A.); “any account otherwise allowing for the anonymisation of the customer account holder or the anonymisation or increased obfuscation of transactions” (Section III.B.); and “including through anonymity-enhancing coins” (Section III.C.).

### A. ANONYMOUS CRYPTO-ASSET ACCOUNTS

Pocher reads Article 79(1) AMLR as directed at financial institutions without developing a detailed doctrinal argument for this interpretation[25]. Although the AMLR does not define the phrase “anonymous crypto-asset accounts,” Article 2(1), point (24) AMLR defines “crypto-asset account” by reference to Article 3, point (19) TFR. Article 3, point (19) TFR defines a crypto-asset account as an account held by an intermediary in the name of one or more natural or legal persons.

In its ordinary sense, ‘anonymous’ denotes the absence of an identifiable person. Read together, the phrase “anonymous crypto-asset account” refers to an account-based custodial arrangement maintained by a regulated intermediary, in which the account holder’s identity cannot be established.

[25] Nadia Pocher, “Distributed Ledger Technologies Between Anonymity and Transparency: AML/CFT Regulation of Cryptocurrency Ecosystems in the EU” (PhD diss., Università di Bologna, KU Leuven, and Universitat Autònoma de Barcelona, 2023), 162–63, https://doi.org/10.48676/unibo/amsdottorato/10659.

This interpretation aligns with the broader structure of the Union AML/CFT framework. Obliged entities must identify and verify their customers in accordance with CDD procedures before establishing or maintaining a business relationship. A crypto-asset account held by a regulated intermediary for a customer whose identity has been verified under CDD is not anonymous.

The next question is whether an identified account nevertheless permits customer anonymisation or the anonymisation or increased obfuscation of transactions.

## B. ANY ACCOUNT OTHERWISE ALLOWING FOR THE ANONYMISATION OF THE CUSTOMER ACCOUNT HOLDER OR THE ANONYMISATION OR INCREASED OBFUSCATION OF TRANSACTIONS

The phrase “any account otherwise” could be interpreted as a catch-all phrase, anchored to the concept of an account maintained by an obliged entity. The provision lists other institutionally maintained financial accounts before introducing the phrase, namely, ‘anonymous bank and payment accounts,’ ‘anonymous passbooks,’ ‘anonymous safe-deposit boxes,’ and ‘anonymous crypto-asset accounts.’ When considering the character of the accounts in the list before the “any account” phrase, it could mean accounts of the same type.

In *Lineas*, the CJEU interpreted the meaning of “financial institution” in Directive 2013/36 and Regulation 575/2013[26]. The definition referred to undertakings whose principal activity was acquiring holdings. When considering the financial context of the regulatory framework, the CJEU excluded undertakings outside the financial sector. The CJEU limited the scope of broadly expressed statutory language. The same interpretative methodology can be applied to the interpretation of the phrase “any account otherwise” within the AML/CFT context.

Recital 160 identifies the prohibition’s purpose as securing effective AML/CFT implementation, while duties of CDD and monitoring the business relationship and transactions, in Articles 20 and 26 AMLR respectively, are assigned to obliged entities who have oversight over accounts. Taken together, these provisions support a reading of the account-based nature of Article 79(1) AMLR.

[26] Joined Cases C-207/22, C-267/22, and C-290/22, *Lineas – Concessões de Transportes and Others*, EU:C:2023:810, paras. 62–63, 65–80.

Interpreting the provision from the CASP’s perspective may be warranted because CASPs are the addressees of the regulatory obligations. Under the principle of legal certainty, rules of law must be clear and precise, and their application must be foreseeable to those subject to them[27]. Accordingly, the relevant consideration is how the provision and the obligations arising from it could reasonably be understood by CASPs.

Recital 160 excludes providers of hardware, software, and self-hosted wallets from the prohibition insofar as they lack ‘access’ to or ‘control’ over assets. The distinction between providers with access to or control over assets and those without connects to the intermediary’s ability to provide or maintain accounts. Having access/control over assets allows CASPs to perform their identification and monitoring duties more proficiently. As such, Recital 160 supports assessing the provision from a CASP’s perspective, as CASPs have direct access to information necessary to comply with the regulation. Wallet records, internal account records, and verified disclosures are at the disposal of the CASP. The CASP’s access to these data facilitates the performance of their duties, disclosure to competent authorities, and transmission of information to other CASPs.

## C. INCLUDING THROUGH ANONYMITY-ENHANCING COINS

The Financial Action Task Force (“FATF”) adopts a risk-based approach (“RBA”) to anonymity-enhancing cryptocurrencies (“AECs”). The FATF identifies such assets as potential red flags for service providers[28]. The FATF’s guidance requires countries and service providers to assess ML/TF risks associated with crypto-asset activities, explicitly including AECs[29]. The

[27] Case C-157/21, *Republic of Poland v European Parliament and Council of the European Union*, EU:C:2022:98 (16 February 2022), para. 319.

[28] Financial Action Task Force, *Virtual Assets Red Flag Indicators of Money Laundering and Terrorist Financing* (September 2020), 9, para. 13, https://www.fatf-gafi.org/content/fatf-gafi/en/publications/Methodsandtrends/Virtual-assets-red-flag-indicators.html.

[29] Financial Action Task Force, *Updated Guidance for a Risk-Based Approach to Virtual*

FATF frames the issue as a mitigation obligation. The EBA ML/TF Risk Factors Guidelines adopt a similar RBA[30]. The anonymity-enhancing features of a product are considered factors that may contribute to an elevated ML/TF risk. Obliged entities are expected to implement risk-sensitive measures, including enhanced CDD where appropriate. Notably, neither the FATF nor the EBA regards the mere presence of anonymity features as a basis for a blanket prohibition.

Nevertheless, it might be argued that the express reference to “anonymity-enhancing coins” represents an explicit legislative choice to prohibit CASPs from keeping accounts involving such assets. Article 2(1), point (25) AMLR defines ‘anonymity-enhancing coins’ by reference to features designed to make a crypto-asset transfer anonymous, ‘either systematically or optionally.’ The accessibility of information through an optional disclosure mechanism does not alter the asset’s classification as an anonymity-enhancing coin. Moreover, construing the phrase as referring to exclusively account-level anonymisation may deprive the provision of its *effet utile*. Recital 160 lends some support to this restrictive view by identifying anonymisation as a feature that may hinder traceability and adequate CDD.

Looking at the legislative history, it can be established that the expression “anonymity-enhancing coins” first appeared during the pre-trilogue process as a separate prohibited object alongside anonymous accounts, passbooks, safe-deposit boxes, and anonymous crypto-asset wallets[31]. The Council’s formulation is the most robust historical basis for the restrictive interpretation.

In contrast, the Commission’s formulation of the text referred only to “anonymous crypto-asset wallets,” while Parliament’s position replaced “wallets” with “accounts” and added the prohibition of accounts allowing “the

---

*Assets and Virtual Asset Service Providers* (October 2021), 55, paras. 172–74, https://www.fatf-gafi.org/content/fatf-gafi/en/publications/Fatfrecommendations/Guidance-rba-virtual-assets-2021.html.

[30] European Banking Authority, para. 23, pg. 8.

[31] Council of the European Union, *AMLR—Proposal for a Regulation of the European Parliament and of the Council on the Prevention of the Use of the Financial System for the Purposes of Money Laundering or Terrorist Financing—Initial Positions of the Three Institutions Prior to Commencement of Trilogues*, information note, doc. 9356/23, 2021/0239 (COD) (May 15, 2023), 1–2, 123–24, 447–48, and 460, https://eur-lex.europa.eu/legal-content/EN/TXT/?uri=consil:ST_9356_2023_INIT. The table records the institutions’ initial positions, not the trilogue negotiations.

increased obfuscation of transactions,” but did not refer specifically to “anonymity-enhancing coins.” The Parliament’s formulation of Recital 93, which later became Recital 160, is particularly significant.

It stated that anonymising instruments or services should be regarded by obliged entities as “factors of higher risk.” It also mandated the Commission to assess the necessity and proportionality of extending the prohibition on anonymous accounts to “privacy wallets, mixers, and tumblers.” Parliament’s formulation favoured an RBA and deferred any possible ban to the future.

The final enacted text combines the Council’s AEC terminology with Parliament’s concerns on accounts that enable increased transaction obfuscation, without adopting either institution’s original formulation in full. Consequently, the express reference to ‘anonymity-enhancing coins’ can be interpreted as an amalgamation of both the Council’s and Parliament’s positions. Anonymity-enhancing coins can be prohibited in cases where transaction obfuscation is increased.

Considering this, the custody arrangement between the CASP and customer is an important factor in assessing the meaning of anonymity-enhancing coins in Article 79(1) AMLR. CASPs control wallets in which customers’ assets are held and record transactions through their internal records. Trades and transfers between platform accounts can be recorded as local database entries without it being on-chain. In this arrangement, protocol privacy does not obfuscate records from the operator’s perspective.

For withdrawals to a self-hosted wallet, the CASP records the customer’s instruction, the destination address, the amount, and the outgoing transaction. Disclosure credentials for the customer’s wallet can corroborate obfuscated transfer information and reveal further activity within the credentials’ technical scope. The accessible information available to the CASP includes its own platform-side records and customer-side transfers enabled by the disclosure credentials.

It follows, then, that the prohibition of anonymity-enhancing coins can only occur when the account furthers the obfuscation of transactions. An account preserving holder identification and verifiable access to the relevant transaction history remains permissible under Article 79(1) AMLR, including when assets conceal transactions from the public.

## D. INTERACTION WITH MICAR

Article 76(3) MiCAR and Article 79(1) AMLR impose cumulative requirements. Article 76(3) MiCAR governs admission to trading and requires the platform operator to be capable of identifying holders and their transaction history. Compliance removes the admission obstacle arising from an inbuilt anonymisation function. It does not confer a general exemption from the prohibition on keeping accounts that enable customer anonymisation or the anonymisation or increased obfuscation of transactions. Article 79(1) AMLR continues to govern the account arrangements through which CASPs provide services involving an admitted asset.

MiCAR distinguishes the operation of a trading platform from the provision of custody and administration of crypto-assets on behalf of clients, which includes hosted custodial wallet services. These activities have different obligations under Articles 75 and 76 MiCAR. For instance, a trading platform could identify its customers and reconstruct their relevant transaction histories through its wallet records, internal account entries, and verified disclosures. Yet a hosted custodial wallet service for the same asset that was approved for admission on the trading platform could maintain an anonymous pool of assets or host an account arrangement that permits customers to conceal transfers through the asset’s privacy features. If the custodian cannot obtain or verify information required for CDD and transaction monitoring, the admitted status of the assets does not have a bearing on the performance of the AML obligations. An arrangement permitting concealment still falls within Article 79(1) AMLR.

A categorical ban interpretation of Article 79(1) AMLR would extend the prohibition to accounts involving anonymity-enhancing coins even where the CASP identifies the customer and retains effective access to the relevant transaction history. Such an interpretation would substantially restrict the practical operation of the exception expressly provided in Article 76(3) MiCAR.

The CJEU’s approach to overlapping regulations supports an interpretation that preserves the operation of both provisions. In *Commission v Éditions Odile Jacob*, the Court held that regulations containing no express rule of priority should be applied coherently[32]. This interpretative method

[32] Case C-404/10 P, *Commission v Éditions Odile Jacob*, EU:C:2012:393, paras. 109–

supports treating Article 76(3) MiCAR as the admission condition and Article 79(1) AMLR as a prohibition directed at the anonymising effects of an account arrangement.

AMLR’s subsequent adoption does not imply a repeal of the MiCAR exception. The account-focused interpretation permits both provisions to operate coherently: Article 76(3) MiCAR excludes assets whose disclosure architecture impedes identification, while Article 79(1) AMLR prohibits account arrangements that frustrate identification or transaction observability, including arrangements involving technically auditable assets. This construction preserves both MiCAR’s exception and AMLR’s prohibition.

## IV. SELECTIVE TRANSPARENCY MODEL

Selective transparency combines transaction confidentiality with disclosure to authorised parties. This approach is consistent with Nardelli, De Sclavis, and Iezzi’s identification of auditable privacy and sharable credentials as fundamental design principles for compliant systems[33]. They define ‘auditability’ as the ability of authorised parties to examine, monitor, and verify transactions, while preserving a reasonable level of privacy[34]. Additionally, they define ‘credentials’ as cryptographic tools, such as digital signatures paired with zero-knowledge proofs, that link user attributes or rights to an individual and enable the disclosure of information[35].

To assess whether disclosure mechanisms can support regulatory oversight in practice, this article adapts the auditability framework developed in Project Stella. Project Stella is a 2020 joint research report published by the European Central Bank and Bank of Japan that focused on balancing confidentiality with auditability in a distributed ledger environment[36]. The report identifies three criteria for the effective auditing of confidential

---

110.

[33] Matteo Nardelli et al., “A Hitchhiker’s Guide to Privacy-Preserving Digital Payment Systems: A Survey on Anonymity, Confidentiality, and Auditability,” *Distributed Ledger Technologies: Research and Practice*, published ahead of print March 31, 2026, 25, sec. 5.3, https://doi.org/10.1145/3801555.

[34] Nardelli et al., “Hitchhiker’s Guide,” 20–23, sec. 4.4.

[35] Nardelli et al., “Hitchhiker’s Guide,” 16, sec. 4.3, n. 28.

[36] European Central Bank and Bank of Japan, *Balancing Confidentiality and Auditability in a Distributed Ledger Environment*, Project Stella, Phase 4 (February 2020), 15–16, https://www.ecb.europa.eu/press/intro/publications/pdf/ecb.miptopical200212.en.pdf.

transaction information: accessibility (Section IV.A), reliability (Section IV.B), and efficiency (Section IV.C).

## A. ACCESSIBİLITY

‘Accessibility’ concerns the auditor’s ability to obtain the information necessary to carry out audits[37]. This information may be obtained either from trusted sources within the blockchain network or directly from identifiable participants. When privacy-enhancing technologies are used, the auditor cannot view or interpret transaction information and must obtain “necessary information,” *e.g.* disclosure credentials, from one of these sources. Trusted sources may include components within a blockchain system, such as a notary service, or credible third parties that implement privacy-enhancing technologies, such as a mixing service. Cooperation between the auditor and these sources is required and can be enforced by the network’s rules, backed by sanctions or loss of access to the network. Where trusted sources are unavailable, the auditor can rely on identifiable transacting parties to obtain the necessary information. The report notes that although disclosure credentials can allow designated third parties to view the original transaction information, they may not ensure accessibility if disclosure depends on participants’ voluntary cooperation[38].

## B. RELIABILITY

‘Reliability’ concerns the auditor’s ability to recover the original transaction information from the necessary information provided, with certainty[39]. Information obtained from trusted sources is treated as reliable. Where information is obtained from identifiable participants, its reliability depends on the existence of a corresponding ledger record against which the auditor can verify its accuracy. If the information cannot be verified against a ledger record, its reliability cannot be ensured.

[37] European Central Bank and Bank of Japan, *Balancing Confidentiality and Auditability*, 16.

[38] European Central Bank and Bank of Japan, *Balancing Confidentiality and Auditability*, 20–21.

[39] European Central Bank and Bank of Japan, *Balancing Confidentiality and Auditability*, 16–17.

## C. EFFICIENCY

‘Efficiency’ concerns the resources required to conduct an audit[40]. These include computational power, data storage, and communication bandwidth. The report notes that auditing confidential transactions consumes varying levels of resources depending on the protocol, and that this consumption may change over time as technology develops. In the extreme case, where the auditor must identify an exact value among many possibilities, the auditing process may become infeasible. When the auditor obtains the necessary information from identifiable participants, efficiency may depend on the network setup. When auditors obtain information from a trusted source, the process is generally sufficiently efficient, as no communication with participants is required.

## D. RECONCEPTUALISING PROJECT STELLA FOR PERMISSIONLESS SYSTEMS

Although Project Stella was developed for permissioned systems, such as interbank payment or securities settlement systems, its framework provides an objective benchmark for evaluating disclosure mechanisms under Article 76(3) MiCAR. Permissionless privacy-enhancing crypto-assets differ because their privacy features are embedded at the protocol level and are not specifically designed for regulatory compliance. They lack a central audit or registration authority, an identity-bound compliance mechanism, and the trusted sources on which many of Project Stella’s assumptions depend on. In their absence, the necessary information must be produced or disclosed by the wallet holder and cryptographically verified against the ledger. Auditability therefore depends on the protocol’s disclosure architecture.

Project Stella treats dependence on voluntary participant cooperation as a weakness because a trustworthy central source can satisfy all three criteria without it. Under Article 76(3) MiCAR, technical accessibility and contractual cooperation answer different questions: whether an implemented protocol mechanism makes the necessary information recoverable and whether a customer can be compelled to use it. The former must exist at admission and cannot be supplied by anticipated cooperation. After admission, a CASP may require use of the mechanism and restrict, suspend, or terminate platform access for refusal.

[40] European Central Bank and Bank of Japan, *Balancing Confidentiality and Auditability*, 17.

Under this reconceptualised model, the CASP is the admission gatekeeper and, after admission, the auditor and contractual enforcer; the identified customer is the disclosing participant. Accessibility is a protocol-level criterion: an implemented mechanism must make relevant transaction information technically recoverable. Contractual terms may compel use of the mechanism and sanction refusal. They cannot create technical accessibility. Reliability depends on cryptographic verification against the ledger, while efficiency depends on the resources needed to reconstruct and verify customer-linked activity.

Admittedly, this form of auditability is weaker than that provided by a permissioned, regulation-by-design system. The proposed selective transparency model remains conditional on the customer relationship and may be incomplete if a customer uses undisclosed wallets, makes ‘out-of-band’ transfers, or refuses to provide additional information. The resulting level of supervisory observability depends on the protocol’s disclosure architecture and the intermediary’s ability to enforce disclosure throughout the customer relationship.

The reconceptualised model provides an objective standard for measuring ‘sufficient’ supervisory oversight. A CASP is considered to have sufficient observability when they can link transactions to identified customers, verify the details and direction of those transactions, and access the necessary deposit and withdrawal data to analyse customer activity. Additionally, the disclosure mechanism of an asset must permit the CASP to identify and fill information gaps, while ensuring all data is verifiable and accessible to authorities.

However, the scope of access to data must comply with the data minimisation principle. Personal data must be adequate, relevant and limited to what is required for the purpose for which they are processed. The CASP should obtain just enough information to discharge its duties. Access to the customer’s entire transaction history, every wallet, or counterparties’ wider activity cannot be presumed necessary merely because disclosure is technically possible or convenient.

## V. PRIVACY-ENHANCING PROTOCOL ASSESSMENT

Privacy-enhancing protocols, such as Zcash and Monero, restrict the visibility of transaction data while allowing wallet holders to provide read-only access *via* disclosure credentials. Zcash uses a hybrid architecture in which transparent and optional shielded pools coexist[41]. By contrast, Monero conceals wallet addresses and transaction amounts by default[42]. These protocols offer a useful comparison because both preserve transactional confidentiality on public, permissionless ledgers, yet differ in the extent to which their disclosure mechanisms can reveal otherwise shielded transactions.

Against this backdrop, the following assessment applies the selective transparency model developed in Section IV to the disclosure mechanisms of Zcash and Monero. Because Article 76(3) establishes an *ex ante* admission test, only mechanisms implemented and operational at the time of admission may satisfy the accessibility requirement. Draft, unimplemented, or announced mechanisms are considered only prospectively. For reference, Table 1 in Appendix I summarises the application of the selective transparency model, distinguishing implemented mechanisms from proposals still under development.

### A. INFORMATIONAL ACCESSIBİLITY OF CONFIDENTIAL TRANSACTIONS

An asset’s protocol must include a disclosure capability that enables a CASP to retrieve confidential transaction information and identify instances where the information available *via* a standing disclosure credential is incomplete or degraded. Post-admission, the CASP may require customers to disclose relevant credentials during onboarding and use contractual terms to compel the retention of transaction-specific data or the provision of additional information. It should be noted that the ability to sanction a customer who refuses to disclose information does not necessarily presuppose that the relevant information is technically accessible. Access to disclosed information depends on the protocol’s ability to reveal transactions linked to a specific customer and to signal when further disclosure is required.

[41] Daira-Emma Hopwood et al., *Zcash Protocol Specification*, version v2026.7.0-187-ge753a6 [NU6.2] (September 3, 2026), 9–10, sec. 1.2, https://zips.z.cash/protocol/protocol.pdf.

[42] SerHack, *Mastering Monero: The Future of Private Transactions* (Guntherkorp, 2018), sec. 3.2, https://masteringmonero.com.

In Zcash, transparent transactions are public, whereas shielded transactions are encrypted. A wallet’s “full viewing key” is a disclosure credential that enables its holder to identify the wallet’s incoming shielded notes and recover the plaintext of its outgoing shielded outputs[43]. Shielded payment addresses are not revealed on-chain. However, the disclosure credential holder can decrypt ciphertext associated with a shielded output and recover a recipient’s diversified address, the shielded amount, and the memo[44].

With this information, a CASP may then compare that address with identified counterparties, other registered customer addresses, disclosed exchange deposit addresses, or addresses listed in sanctions lists. A match could support transaction monitoring, suspicious-activity reporting, or deposit and withdrawal controls. However, its evidentiary value remains limited, given that Zcash supports the use of unlinkable diversified addresses. Address matching can corroborate, but cannot itself establish, a recipient’s identity. Diversified addresses are, at most, useful for addresses that are already associated with an identified person or legal entity.

A further limitation could arise from a sender setting a “null value” for the outgoing viewing key of a particular output. This would result in the use of random data for the outgoing-recovery ciphertext, preventing a CASP from decrypting that output with the customer’s disclosed credential[45]. However, this does not prevent the CASP from detecting spends of notes it had already identified. If it knows all wallet-associated inputs and accounts for shielded and transparent value movements and transaction fees, it may infer an aggregate amount not represented by outputs it can recover. This detection method does not reveal a recipient address, identify a particular shielded output, or distinguish a third-party payment from unrecoverable change. It may nevertheless justify flagging an account for further review by the CASP.

[43] Hopwood et al., *Zcash Protocol Specification*, 10, 38–40, 73, 75–76, secs. 4.2.2–4.2.3, 4.20.3, and 4.22.

[44] Hopwood et al., *Zcash Protocol Specification*, 44–45, 71, 73, secs. 4.5, 4.6, 4.20.1, and 4.20.3.

[45] Hopwood et al., *Zcash Protocol Specification*, 20, 47–48, 55, 57, 71, 73, 75–76, secs. 3.4, 4.7.2–4.7.3, 4.13–4.14, 4.20.1, 4.20.3, and 4.22.

The CASP can enforce the terms of service with the customer. The CASP may request an explanation of the source or destination of funds, accompanied by relevant off-chain financial records, in order to resolve the informational discrepancy.

In contrast, transaction information in Monero is more constrained. Monero is private by default, with no transparent layer. A wallet holder may disclose a credential called a “private view key,” allowing a CASP to scan the blockchain for the wallet’s incoming outputs and recover their amounts, but transaction reconstruction does not reveal which of those outputs have been spent[46]. Identifying spent outputs requires access to additional wallet-derived material, specifically the cryptographic identifiers published when outputs are spent, known as “key images”[47].

Although key images may be shared by the customer to facilitate the reconstruction of outgoing transfers, this capability is not inherent to Monero’s private view key. Consequently, uncooperative customers can conceal outgoing transfers because they are not automatically detectable. Under Monero’s current ring-signature model, change outputs appear as ordinary incoming transfers. Although a CASP may infer that a particular incoming output is likely change by correlating transaction timing or other contextual information, such inferences remain probabilistic and cannot establish with certainty that relevant transaction information has been withheld. Because incomplete disclosure is generally not detectable, contractual disclosure obligations alone would be ineffective.

To remedy this deficiency, Monero developers proposed a new addressing protocol called “Carrot,” which should be integrated into the planned Full-Chain Membership Proofs (FCMP++) upgrade[48]. Under the

[46] koe et al., *Zero to Monero: A Technical Guide to a Private Digital Currency; for Beginners, Amateurs, and Experts*, 2nd ed. (self-published, 2020), 37, sec. 4.1, https://web.getmonero.org/library/Zero-to-Monero-2-0-0.pdf.

[47] SerHack, *Mastering Monero*, 119–20, sec. 5.3.2.2. SerHack notes that the inability to reveal outgoing transactions is a design choice, since such disclosure would undermine the spend ambiguity on which ring-signature privacy depends. A key image is an elliptic-curve point computed from an output’s one-time private key; it is published when the output is spent and checked against the ledger’s key-image set during balance recovery to determine spentness.

[48] Monero Project. “FCMP++ HF.” Milestone no. 1, monero-project/monero, GitHub. Last modified August 23, 2026. https://github.com/monero-project/monero/milestone/

proposed addressing protocol, an optional key hierarchy would enable automatic, opt-in wallet-balance recovery, including identifying incoming outputs, spent outputs, and their amounts[49]. However, the Carrot protocol does not reveal recipient addresses in the same manner as Zcash. Customer cooperation is required to obtain the recipient address of outgoing payments in addition to “OutProof” data, which would allow the CASP to cryptographically prove that an amount from a disclosed wallet was transferred to a particular recipient address[50].

These disclosure mechanisms operate under standard wallet protocols, not blockchain consensus rules. They enable monitoring only of customer-linked activity conducted through disclosed wallets. They do not establish the completeness of a customer’s holdings or prevent evasion through undisclosed wallets, out-of-band transfers, non-standard transaction construction, collusion with counterparties, or refusal to provide additional information. These limitations apply to both Zcash and Monero.

Within that shared limitation, however, the critical distinction lies in the detectability of incomplete disclosure. Monero’s current private view key architecture does not provide automatic wallet balance recovery or spend detection. Although outgoing transfers may sometimes be inferred from ring-signature behaviour, precise balance recovery and spend detection require additional disclosure material. By contrast, a Zcash full viewing key enables reconstruction of the ordinary flow of shielded incoming and outgoing transactions associated with the customer and could reveal discrepancies that

---

1; Brandon Goodell et al., *An Audit of the FCMP++ Addressing Protocol: CARROT* (Cypher Stack, November 22, 2024), https://github.com/cypherstack/carrot-audit/blob/main/latex/Carrot-final.pdf; Brandon Goodell et al., *CARROT Audit Follow-Up* (Cypher Stack, September 10, 2025), https://github.com/jeffro256/carrot/blob/master/audits/Cypherstack-v2.0-followup.pdf; Jeffro, “Carrot,” jeffro256/carrot repository, GitHub, March 31, 2026, https://github.com/jeffro256/carrot/blob/8565b5f6735a8101ed1e3436d898d376e791fb64/carrot.md.

[49] Jeffro, “Carrot Addressing Protocol & Outgoing View Keys,” presentation in “MoneroTopia26 Confer in CDMX | FRI, FEB 13TH! DAY 2: PART 1,” streamed by Monero Talk, February 13, 2026, YouTube video, at 2:20:49, https://www.youtube.com/watch?v=87xayqeQY2E.

[50] Monero Project, “How to Prove a Payment Was Made,” User Guides, May 31, 2020, https://www.getmonero.org/resources/user-guides/prove-payment.html. An “OutProof” is a cryptographic proof demonstrating that a particular transaction transferred a specified amount to a specified recipient address.

warrant further disclosure from customers. Consequently, Zcash provides relatively greater informational accessibility than Monero’s current pre-Carrot disclosure architecture.

## B. RELIABILITY OF DISCLOSED INFORMATION

The reliability criterion concerns an auditor’s ability to independently verify that information provided by a customer is consistent with the ledger. Although a CASP’s terms of service may compel a customer to disclose additional information, such a contractual obligation does not necessarily establish the accuracy or completeness of the information.

In Zcash, control of a full viewing key provides protocol-level assurance that associated shielded data are reliable. Specifically, where a shielded output was constructed using the corresponding full viewing key, a CASP can recover a recipient’s diversified address, the transaction amount, and memo. Once the disclosure credential has been revealed, the CASP does not need to rely on the customer’s continual cooperation to independently verify the transaction information.

However, the reliability of the information is conditional. As noted in Section V.A, a customer may suppress outgoing recovery for a particular output by setting a null value for the outgoing viewing key. If an unexplained aggregate balance discrepancy is detected, the CASP may compel an explanation from the customer according to the terms of service. This is a contractual disclosure obligation that does not restore protocol-level reliability. Where suppressed information is substantiated by off-chain documentation such as bank statements, receipts, contracts, or invoices, the documentation might not be independently verifiable against the ledger in the same manner as cryptographic data. Consequently, the reliability of off-chain documentation is contingent upon the evidentiary probity of the supporting records and the degree to which they can be corroborated with the blockchain.

Monero’s current private view key disclosure architecture presents a different challenge. The private view key allows detection of incoming transfers but does not independently detect spends or allow for full recovery of a wallet’s balance. The CASP relies on customers’ cooperation to disclose key images and payment material. If the customer provides key images, the CASP can import the images into a view-only wallet and reconcile the wallet’s balance. If the customer provides payment material for particular outgoing transactions, an OutProof can further enable the CASP to verify that an amount was transferred to a recipient’s address. These mechanisms make individual disclosed claims independently verifiable against the ledger. They do not establish that the customer has disclosed all key images or payment proofs. Monero ensures reliability for particular verified disclosures, but it does not provide reliability for complete wallet-level monitoring.

Monero’s planned FCMP++ upgrade could improve information accessibility by enabling the independent detection of spent outputs and the recovery of wallet balances, using Carrot’s new optional key hierarchy. Nevertheless, this capability would not automatically make recipient addresses accessible. OutProofs must still be disclosed by the customer to supplement wallet-level monitoring. This arrangement (Carrot + OutProofs) could be comparable to Zcash’s full viewing key architecture, but a distinction is that once transaction-specific proof material for an outgoing payment is revealed, the CASP can reliably verify that payment claim against the ledger. However, in Zcash, where transaction recovery is deliberately suppressed and no independently verifiable transaction-specific material is available, the CASP must rely on off-chain proof.

These wallet-level disclosure mechanisms provide a basis for independently verifying customer-provided information. Their reliability derives from the protocol’s cryptographic design and the integrity of the distributed ledger. Accordingly, although privacy-enhancing protocols may limit the completeness of the information immediately available to the auditor, they do not necessarily prevent the auditor from obtaining additional information whose authenticity can be verified with a high degree of confidence. Because transaction-specific disclosure mechanisms depend on the retention of relevant wallet data, intermediaries may contractually require customers to preserve that data or provide periodic disclosures throughout the business relationship.

## C. EFFICIENCY OF THE AUDIT PROCESS

The efficiency criterion assesses the resources required to audit transactions. A distinction should be made between the resources needed to operate and maintain the network (*e.g.*, node synchronisation and block validation) and those required for the audit process itself. This criterion focuses on the latter: the computational and communication resources required to use a disclosed credential to reconstruct and verify a customer’s confidential transactions. Because the contents of confidential transactions are not public in the same way as on transparent ledgers, an auditor cannot simply search for a customer’s address on a blockchain explorer. Instead, the auditor must scan the ledger outputs against a disclosed credential to identify which outputs belong to the customer.

In Zcash, wallets operate within both transparent and shielded pools. Shielded transactions use zero-knowledge proofs to conceal the sender, recipient, and amount, resulting in a more complex transaction structure than in transparent-only systems[51]. In order to detect outputs associated with a customer’s wallet, the CASP must perform trial decryption on shielded transactions[52]. This wallet-scanning process is relatively more resource intensive than locating outputs from the transparent pool.

Unlike Zcash, Monero transactions are private by default, so trial decryption must be performed when scanning for wallet-associated outputs. This process can become computationally expensive at scale. To improve wallet scanning times, Monero has introduced view tags, which add a one-byte hint to each output[53]. When scanning an output, the wallet first checks for a matching view tag. A mismatch allows the wallet to discard the output without performing the more computationally intensive cryptographic checks. A matching view tag triggers a full cryptographic check to establish whether the output belongs to the wallet. Wallet scanning is the primary resource cost of view key-based auditing in Monero, and this cost is incurred continuously as the ledger grows. Communication is an additional cost to efficiency. Obtaining signed key images for newly received outputs requires further coordination with the customer. If Carrot is implemented, this could potentially reduce the communication burden by enabling optional spend detection through a standing disclosure credential.

---

[51] Fabian Stiehle et al., “Modeling the Block Verification Time of Zcash,” in *2021 IEEE European Symposium on Security and Privacy Workshops (EuroS&PW)* (IEEE, 2021), 414, https://doi.org/10.1109/EuroSPW54576.2021.00049.

[52] Hopwood et al., *Zcash Protocol Specification*, 72–73, sec. 4.22.

[53] J-berman, “Add View Tags to Outputs to Reduce Wallet Scanning Time,” pull request no. 8061, monero-project/monero, GitHub, November 15, 2021, https://github.com/monero-project/monero/pull/8061.

Wallet-scanning costs increase linearly with the auditor’s customer base and may place substantial demands on infrastructure when thousands of credentials must be scanned. That burden does not make auditing infeasible: improved hardware, software optimisation, indexing, batching, parallelisation, and other high-volume data-processing practices can support operation at scale. Efficiency should therefore be assessed as operational feasibility, which depends on the volume of monitored activity and the resources needed for scanning, processing and verifying disclosed information.

## VI. RIGHTS-BASED INTERPRETATION OF TRANSACTION HISTORY

Nakamoto suggests that privacy could be preserved by “keeping public keys anonymous” and separating addresses from real-world identities[54]. Nakamoto compares this arrangement to a stock exchange, where the timing and size of trades are public while the identities of the parties are not. Even so, Nakamoto acknowledges the limits of the model: multi-input transactions can reveal common ownership, and the exposure of a single key can cascade to the association of other transactions. Even if blockchain transactions are pseudonymous, a person could become identifiable through clustering heuristics, mapping addresses to services, and address reuse[55].

Privacy-enhancing crypto-assets have responded to this loss of on-chain privacy by implementing cryptographic techniques at the protocol level, such as zero-knowledge proofs, ring signatures, and stealth addresses. The privacy interests protected by these mechanisms[56] fall within the rights to respect for private life and to the protection of personal data guaranteed by Articles 7 and

---

[54] Satoshi Nakamoto, *Bitcoin: A Peer-to-Peer Electronic Cash System* (2008), 6, sec. 10, https://bitcoin.org/bitcoin.pdf.

[55] Sarah Meiklejohn et al., “A Fistful of Bitcoins: Characterizing Payments Among Men with No Names,” *Communications of the ACM* 59, no. 4 (2016): 88, https://doi.org/10.1145/2896384.

[56] The desire to safeguard privacy is a motivating factor in many privacy-enhancing crypto-asset white papers for personal security, consumer protection, safe acquisition/transaction, and compliance reasons. *See* Pocher, “Obfuscation and Traceability,” 105, sec. 4.2.1 Anonymity Enhanced Currencies.

8 of the Charter. Accordingly, Article 76(3) MiCAR must be interpreted in conformity with these rights.

This section examines the personal data character of blockchain information and the data access consequences of the competing interpretations of Article 76(3) MiCAR advanced in Section II.C. The section assesses the scope of collection, retention, and disclosure required for supervision, considering the mechanisms examined in Section V.

## A. PSEUDONYMOUS BLOCKCHAIN DATA AS PERSONAL DATA

As obliged entities under the Union’s AML framework, CASPs conduct CDD, monitor for, and report suspicious activity to the competent authorities. Their statutory basis is set out in Articles 20 and 26 AMLR, which address CDD and ongoing monitoring, and in Article 69 AMLR, which governs the assessment and reporting of suspicious activity. Article 77 AMLR further requires that records be kept for five years.

The provision of crypto-asset services involves the processing of personal data, and CASPs are required to comply with data protection laws[57], in particular, the General Data Protection Regulation (“GDPR”)[58]. The GDPR forms part of the broader Union legal order against which Article 76(3) MiCAR must be interpreted. Finck identifies data minimisation, purpose limitation, the allocation of controller responsibility, and the difficulty of modifying or erasing replicated records as central points of tension between blockchain systems and the GDPR[59].

The concept of personal data is not confined to identifiers collected during onboarding. It may also extend to pseudonymous on-chain data. The European Data Protection Board observes that public keys, wallet addresses, and transaction metadata may constitute personal data if they permit the identification of a natural person[60]. The characterisation of personal data depends on the identifiability of the data subject by means that are reasonably likely to be used, taking account of all objective factors, including the cost and time required for identification, the technology available at the time of processing, and technological developments[61].

[57] MiCAR, recital 117.

[58] Regulation 2016/679 of the European Parliament and of the Council of 27 April 2016 on the Protection of Natural Persons with Regard to the Processing of Personal Data and on the Free Movement of Such Data, and Repealing Directive 95/46/EC (General Data Protection Regulation), 2016 O.J. (L 119) 1 [hereinafter GDPR].

[59] Michèle Finck, *Blockchain and the General Data Protection Regulation: Can Distributed Ledgers Be Squared with European Data Protection Law?* (Publications Office of the European Union, 2019).

In *European Data Protection Supervisor (“EDPS”) v Single Resolution Board (“SRB”)*, the SRB collected identity, ownership, and comment data from Banco Popular shareholders and creditors during a right-to-be-heard process[62]. The comments were later transmitted to Deloitte in pseudonymised form for assessment, without providing Deloitte with access to the registration database. The registration database enabled the SRB to link comments to individual participants. The CJEU held that pseudonymised data should not automatically be treated as personal data in every case or for every person other than the controller[63]. Pseudonymisation may prevent third parties from identifying the data subject, as the data subject is no longer identifiable to them. However, where a third party can reasonably link pseudonymised data to a data subject, including by cross-checking it against other information, the data subject must be treated as identifiable. Conversely, for a party that retains the means of attribution, as the SRB did through the registration database, the data were considered personal data.

This standard is often met when applied to CASPs. A CASP onboards and verifies the customer, maintains due diligence records, and may receive disclosure credentials linking shielded wallet activity to that customer. In those circumstances, the CASP has means that are reasonably likely to be used to attribute the relevant on-chain activity to an identified person. Even where the credential exposes only part of that activity, the data it reveals, once attributed to the customer’s verified identity, relate to an identified person and constitute personal data in the CASP’s hands. The attribution may be supplemented by off-chain information, residual on-chain metadata, transaction or account records, and intelligence from blockchain analytics providers.

[60] European Data Protection Board, *Guidelines 02/2025 on Processing of Personal Data Through Blockchain Technologies*, version 2.0 (July 7, 2026), 7–8, paras. 26–30, https://www.edpb.europa.eu/documents/guideline/guidelines-on-processing-of-personal-data-through-blockchain-technologies_en.

[61] GDPR, recital 26; Case C-582/14, *Patrick Breyer v. Bundesrepublik Deutschland*, EU:C:2016:779.

[62] Case C-413/23 P, *European Data Protection Supervisor v. Single Resolution Board* [*EDPS v. SRB*], EU:C:2025:645.

[63] *EDPS v. SRB*, paras. 85–87.

Where customer-linked data are transmitted to competent authorities, their character must be assessed, following *EDPS v SRB*, from the recipient’s perspective. Blockchain data would remain personal data in the hands of those authorities where the transmission includes identifying information, or where the authority can reasonably access the means necessary to attribute the data to individuals.

The systematic retention, analysis, and transmission of personal data engage the rights protected by Articles 7 and 8 of the Charter. In *Digital Rights Ireland*, the CJEU confirmed that, for the purpose of establishing an interference, the sensitivity of the data and the existence of adverse consequences for the persons affected are immaterial[64]. The retention and processing of personal data may constitute interference, and access to or transmission of that data to public authorities may constitute further interference. A comparable analysis underpins *Österreichischer Rundfunk*, in which the CJEU held that the communication of personal data to a public authority constitutes an interference[65].

Controlled disclosure makes the information available to the CASP and competent authorities for defined supervisory purposes. A public reconstructability requirement would extend accessibility to an unrestricted audience where it is possible for transaction information to be attributed to an individual.

## B. PROPORTIONALITY ANALYSIS

The two competing interpretations of Article 76(3) MiCAR outlined in Section II.C determine the scope of access to customer-linked information.

[64] Joined Cases C-293/12 and C-594/12, *Digital Rights Ireland*, EU:C:2014:238, paras. 32–36.

[65] Joined Cases C-465/00, C-138/01, and C-139/01, *Österreichischer Rundfunk and Others*, EU:C:2003:294, para. 83. The case considers Article 8 of the European Convention on Human Rights, which is reflected in Article 7 of the Charter.

Under the moderate interpretation, the on-chain information must be publicly reconstructable. Under the narrow interpretation, selective transparency allows permissioned access to relevant blockchain information. Where that information constitutes personal data under Section VI.A, the extent of access, retention, and disclosure must be assessed under Articles 7 and 8, against Article 52(1) of the Charter.

Traditionally, the Union legislature enjoys broad discretion in enacting measures against ML and threats to the financial system. However, any limitation of Articles 7 and 8 of the Charter must be prescribed by law, respect the essence of the rights affected, pursue an objective of general interest, as well as satisfy (1) suitability, (2) necessity, and (3) proportionality[66]. The limitation is provided for by law under Article 76(3) MiCAR. While the protection of financial stability, market integrity, and the fight against ML/TF constitute objectives of general interest, the remaining three elements require further assessment.

### 1. Suitability

Requiring public reconstructability under the moderate interpretation is an appropriate means of supporting the fight against ML/TF. On transparent blockchains, such as Bitcoin, publicly accessible transaction records allow CASPs to more easily trace flows, identify patterns, and corroborate customer disclosures without obtaining wallet-specific disclosure credentials. Access to historical records also reduces dependence on continued customer cooperation. These capabilities facilitate AML checks, transaction monitoring, and the investigation of suspicious activity. Although public reconstructability might be appropriate, the requirement is unnecessary if an equally effective, less restrictive means can achieve the same legitimate objective.

[66] Joined Cases C-92/09 and C-93/09, *Volker und Markus Schecke GbR and Hartmut Eifert v. Land Hessen*, EU:C:2010:662, para. 65.

## 2. Necessity

Necessity requires that a measure go no further than required to achieve its legitimate objective. Under the CJEU’s formulation of the necessity element in *WM and Sovim*, the interference must be limited to what is strictly necessary, such that the objective could not be achieved in an equally effective manner through less restrictive means[67].

In *WM and Sovim*, the CJEU acknowledged that public access to beneficial ownership information could contribute to upholding the integrity of the financial system as well as combating ML/TF[68]. Nevertheless, it held that the additional benefit of public access to information, including how it ‘would also help’ in criminal investigations, did not establish strict necessity[69]. The additional benefit of public access did not offset the considerably greater interference with the rights protected by Articles 7 and 8 of the Charter[70]. The judgment distinguishes the usefulness of wider information availability from its necessity, while requiring any additional benefits to be weighed against the additional interference.

In *Landeshauptstadt Wiesbaden*, the CJEU upheld the proportionality of mandatory inclusion of two fingerprints in identity cards[71]. The CJEU considered an impact assessment, which found that requiring two fingerprints in identity cards was the ‘most effective’ option in achieving the objective of combating false identity cards and improving document authentication[72]. The CJEU also considered the Advocate General’s observation that using only limited characteristics of fingerprints (the ‘minutiae’ fingerprints option) did not offer the same guarantees as two fingerprints[73]. The CJEU further noted that Member States use different fingerprint identification technologies and that the use of minutiae has the “effect of compromising the attainment of the interoperability objective[74].” The judgment demonstrates that where there are two measures that pursue the same legitimate objective, the more intrusive measure may be justified if the alternative is less effective and would impede the attainment of that objective.

[67] Joined Cases C-37/20 and C-601/20, *WM and Sovim SA v. Luxembourg Business Registers*, EU:C:2022:912, para. 64–65.

[68] *WM and Sovim*, para 30.

[69] *WM and Sovim*, para 75.

[70] *WM and Sovim*, paras. 85–86.

[71] Case C-61/22, *RL v Landeshauptstadt Wiesbaden*, EU:C:2024:251.

[72] *Landeshauptstadt Wiesbaden*, para. 103.

[73] *Landeshauptstadt Wiesbaden*, para. 104.

[74] *Landeshauptstadt Wiesbaden*, para. 104.

However, the factual basis of *Landeshauptstadt Wiesbaden* is distinguishable. In that case, two fingerprints were necessary to achieve a specific technical objective, that being interoperability between different identification technologies. By contrast, public visibility is not inherently essential for cryptographic verification or interoperability between CASP trading platforms verifying the same underlying protocol. This function may be performed through permissioned access to information, provided that the implemented disclosure mechanism supplies the required data and allows for independent verification. Moreover, the biometric information considered in *Landeshauptstadt Wiesbaden* was stored on a secure identity card. Public reconstructability entails a different information sharing arrangement where transaction histories remain accessible to an unrestricted number of persons, including those without any AML compliance duties.

Given that permissioned access to information allows CASPs to record transactions, investigate suspicious activity and report it to competent authorities, controlled disclosure does not materially impair those functions. The perceived benefits of public reconstructability do not, without further justification, establish that it is strictly necessary. Any demonstrated incremental benefit of public reconstructability would require separate justification against the greater interference with privacy and data protection under the principle of proportionality.

### 3. Proportionality

Proportionality in the strict sense requires the additional supervisory benefits of public reconstructability to be weighed against its disadvantages. The balancing must consider the scope and persistence of financial data exposure, its effects on counterparties, and the available safeguards under controlled disclosure.

On a transparent blockchain, leaked customer identification information linked to an address could enable both retrospective blockchain analytics and prospective tracing of transactions. Exposure can reach beyond the affected customer to include counterparties who may not have an established business relationship with a CASP. The seriousness of the interference lies in the continual accessibility of financial records for attribution, correlation, and profiling by an unrestricted number of persons. Improved cybersecurity after a breach of a CASP’s platform or offering complimentary credit monitoring subscriptions cannot erase customer-linked records from an immutable public ledger. Although leaked data related to privacy-enhancing crypto-assets may weaken protections by reducing the effective anonymity set or allow for probabilistic identification of the real spent output[75], the exposure impact is relatively lower when compared to completely transparent blockchains with little, to no, privacy features.

Moreover, requiring public reconstructability would exclude privacy-enhancing crypto-assets from regulated markets, including assets capable of supporting effective supervision. Such exclusion restricts customer choice and risks redirecting activity to unregulated trading platforms outside the Union. CASPs and regulators would lose access to transaction information they would otherwise have access to through selective transparency.

## CONCLUSION

Article 76(3) MiCAR does not require public traceability where sufficient controlled disclosure is available. The provision sets a conditional pre-admission test: the protocol must have the technical capability to identify holders and reconstruct transaction histories linked to customers. Once a crypto-asset is admitted, operational rules and contractual agreements may require customers to exercise that capability and to retain or provide the required disclosure materials.

Article 79(1) AMLR prohibits CASPs from keeping accounts that undermine customer identification or effective transaction monitoring. It does not impose a categorical ban on privacy-enhancing crypto-assets. Disclosure credentials provide sufficient information for CDD, ongoing monitoring, and reporting of transactions.

[75] George Kappos, Haaroon Yousaf, Mary Maller and Sarah Meiklejohn, “An Empirical Analysis of Anonymity in Zcash,” in 27th USENIX Security Symposium (USENIX Security 18) (USENIX Association, 2018); Malte Möser, Kyle Soska, Ethan Heilman, Kevin Lee, Henry Heffan, Shashvat Srivastava, Kyle Hogan, Jason Hennessey, Andrew Miller, Arvind Narayanan and Nicolas Christin, “An Empirical Analysis of Traceability in the Monero Blockchain,” *Proceedings on Privacy Enhancing Technologies* 2018, 3 (2018).

When the transparency model is applied to the protocols examined in Section V, the results differ. Zcash conditionally meets the accessibility threshold. A full viewing key allows for the reconstruction of customer-linked shielded inflows and outflows and detection of known spends. Where outgoing information is suppressed, supplementary evidence may be provided. Monero, in its current form, is unable to satisfy the accessibility element because the private view key cannot reliably identify spent outputs or indicate the absence of the key-image material required to reconstruct outgoing transactions.

Where controlled disclosure enables competent intermediaries to supervise trading in privacy-enhancing crypto-assets effectively, mandatory public traceability is neither necessary nor proportionate. Article 52(1) of the Charter requires that any limitation on the rights recognised in Articles 7 and 8 be proportionate and not exceed what is strictly necessary to achieve a recognised public-interest objective. Targeted, verifiable access to customer-linked transaction histories is a less restrictive means of achieving the regulatory objective than imposing full public traceability. Exclusion of a privacy-enhancing crypto-asset from a trading platform remains justified only where its disclosure mechanism fails to provide the supervisory access the CASP needs to meet its obligations.

# APPENDIX I

**Table 1**. Zcash and Monero compared under the selective transparency model. The grey column highlights future implementation.

| **Criterion** | **Zcash** | **Monero** (current) | **Monero** (post-Carrot) |
| --- | --- | --- | --- |
| **Accessibility** | **Conditionally met**<br>Full viewing key reveals ordinary inflows and outflows. Known spends remain detectable; suppressed outgoing details may require follow-up. | **Not met**<br>View key reveals inflows, not spends. Key images are needed; withheld disclosures are generally undetectable. | **Prospective and conditional**<br>Optional credentials could reveal spends and balances. Recipient details still require customer disclosure and OutProof material. |
| **Reliability** | **Met for recovered data**<br>Recovered data are verifiable. Off-chain explanations for suppressed outputs lack equivalent cryptographic assurance. | **Met for individual claims only**<br>Key images and OutProofs verify disclosed claims, but cannot establish that all relevant material was disclosed. | **Prospectively met**<br>Carrot could support spend and balance verification. Retained OutProof material enables verification of particular recipient-specific payments. |
| **Efficiency** | **Conditionally feasible**<br>Shielded scanning requires trial decryption. Ordinary monitoring needs little ongoing customer input; costs depend on scale and resources. | **Conditionally feasible**<br>Continuous scanning plus recurring key-image disclosures. View tags reduce scanning work; customer coordination adds cost. | **Potential improvement**<br>Standing credentials could reduce dependence on key-image exchanges. Scanning and payment-proof disclosure remain. |

# ABBREVIATIONS

| | |
|---|---|
| **AEC** | Anonymity-Enhancing Cryptocurrency |
| **AML** | Anti-Money Laundering |
| **AMLR** | Anti-Money Laundering Regulation |
| **CASP** | Crypto-Asset Service Provider |
| **CDD** | Customer Due Diligence |
| **CFT** | Combating the Financing of Terrorism |
| **Charter** | Charter of Fundamental Rights of the European Union |
| **CJEU** | Court of Justice of the European Union |
| **EBA** | European Banking Authority |
| **EDPS** | European Data Protection Supervisor |
| **ESMA** | European Securities and Markets Authority |
| **FATF** | Financial Action Task Force |
| **FCMP++** | Full-Chain Membership Proofs (forthcoming Monero protocol upgrade) |
| **GDPR** | General Data Protection Regulation |
| **ML** | Money Laundering |
| **MiCAR** | Markets in Crypto-Assets Regulation |
| **RBA** | Risk-Based Approach |
| **RTS** | Regulatory Technical Standards |
| **SRB** | Single Resolution Board |
| **TF** | Terrorist Financing |
| **TFR** | Transfer of Funds Regulation |

# BIBLIOGRAPHY

Azgad-Tromer, Shlomit, Joey Garcia, and Eran Tromer. “The Case for On-Chain Privacy and Compliance.” *Stanford Journal of Blockchain Law & Policy* 6 (2023): 265–96. https://stanford-jblp.pubpub.org/pub/onchain-privacy-compliance.

Chipolina, Scott. “Binance Delisting Sparks Privacy Concerns.” *Financial Times*, February 9, 2024. https://www.ft.com/content/971ac694-f250-412c-9fe0-f956378a751a.

Council of the European Union. *AMLR—Proposal for a Regulation of the European Parliament and of the Council on the Prevention of the Use of the Financial System for the Purposes of Money Laundering or Terrorist Financing—Initial Positions of the Three Institutions Prior to Commencement of Trilogues*. Information note, doc. 9356/23, 2021/0239 (COD). May 15, 2023. https://eur-lex.europa.eu/legal-content/EN/TXT/?uri=consil:ST_9356_2023_INIT.

European Banking Authority. *Final Report: Guidelines Amending Guidelines EBA/2021/02 on Customer Due Diligence and the Factors Credit and Financial Institutions Should Consider When Assessing the Money Laundering and Terrorist Financing Risk Associated with Individual Business Relationships and Occasional Transactions*. EBA/GL/2024/01, January 16, 2024.

European Central Bank and Bank of Japan. *Balancing Confidentiality and Auditability in a Distributed Ledger Environment*. Project Stella, Phase 4. February 2020. https://www.ecb.europa.eu/press/intro/publications/pdf/ecb.miptopical200212.en.pdf.

European Commission. *Proposal for a Regulation of the European Parliament and of the Council on the Prevention of the Use of the Financial System for the Purposes of Money Laundering or Terrorist Financing*. COM(2021) 420 final, 2021/0239 (COD). July 20, 2021. https://eur-lex.europa.eu/legal-content/EN/TXT/?uri=celex:52021PC0420.

European Data Protection Board. *Guidelines 02/2025 on Processing of Personal Data Through Blockchain Technologies*. Version 2.0. July 7, 2026. https://www.edpb.europa.eu/documents/guideline/guidelines-on-processing-of-personal-data-through-blockchain-technologies_en.

Financial Action Task Force. *Updated Guidance for a Risk-Based Approach to Virtual Assets and Virtual Asset Service Providers*. October 2021. https://www.fatf-gafi.org/content/fatf-gafi/en/publications/Fatfrecommendations/Guidance-rba-virtual-assets-2021.html.

Financial Action Task Force. *Virtual Assets Red Flag Indicators of Money Laundering and Terrorist Financing*. September 2020. https://www.fatf-gafi.org/content/fatf-gafi/en/publications/Methodsandtrends/Virtual-assets-red-flag-indicators.html.

Finck, Michèle. *Blockchain and the General Data Protection Regulation: Can Distributed Ledgers Be Squared with European Data Protection Law?* Publications Office of the European Union, 2019. https://doi.org/10.2861/535.

Goodell, Brandon, Rigo Salazar, and Freeman Slaughter. *An Audit of the FCMP++ Addressing Protocol: CARROT*. Cypher Stack, November 22, 2024. https://github.com/cypherstack/carrot-audit/blob/main/latex/Carrot-final.pdf.

Goodell, Brandon, Rigo Salazar, Freeman Slaughter, and Luke Szramowski. *CARROT Audit Follow-Up*. Cypher Stack, September 10, 2025. https://github.com/jeffro256/carrot/blob/master/audits/Cypherstack-v2.0-followup.pdf.

Goodell, Geoff, and Tomaso Aste. “Can Cryptocurrencies Preserve Privacy and Comply with Regulations?” *Frontiers in Blockchain* 2 (2019): 4. https://doi.org/10.3389/fbloc.2019.00004.

Hopwood, Daira-Emma, Sean Bowe, Taylor Hornby, and Nathan Wilcox. *Zcash Protocol Specification*. Version v2026.7.0-187-ge753a6 [NU6.2]. September 3, 2026. https://zips.z.cash/protocol/protocol.pdf.

Hughes, Eric. “A Cypherpunk’s Manifesto.” March 9, 1993. https://www.activism.net/cypherpunk/manifesto.html.

J-berman. “Add View Tags to Outputs to Reduce Wallet Scanning Time.” Pull request no. 8061, monero-project/monero, GitHub, November 15, 2021. https://github.com/monero-project/monero/pull/8061.

Jeffro. “Carrot Addressing Protocol & Outgoing View Keys.” Presentation in “MoneroTopia26 Confer in CDMX | FRI, FEB 13TH! DAY 2: PART 1.” Streamed live February 13, 2026. YouTube video. https://www.youtube.com/watch?v=87xayqeQY2E.

Jeffro. “Carrot.” jeffro256/carrot repository, GitHub, March 31, 2026. https://github.com/jeffro256/carrot/blob/8565b5f6735a8101ed1e3436d898d376e791fb64/carrot.md.

Kappos, George, Haaroon Yousaf, Mary Maller and Sarah Meiklejohn. “An Empirical Analysis of Anonymity in Zcash.” In 27th USENIX Security Symposium (USENIX Security 18), 463–77. USENIX Association, 2018. https://www.usenix.org/conference/usenixsecurity18/presentation/kappos.

Koe, Kurt M. Alonso, and Sarang Noether. *Zero to Monero: A Technical Guide to a Private Digital Currency; for Beginners, Amateurs, and Experts*. 2nd ed. Self-published, 2020. https://web.getmonero.org/library/Zero-to-Monero-2-0-0.pdf.

Kokorin, Ilya. “The Anatomy of Crypto Failures and Investor Protection Under MiCAR.” *Capital Markets Law Journal* 18, no. 4 (2023): 500–525. https://doi.org/10.1093/cmlj/kmad019.

Kraken. “Support for Monero (XMR) in Europe.” Kraken Support, March 31, 2025. https://support.kraken.com/articles/support-for-monero-xmr-in-europe.

Meiklejohn, Sarah, Marjori Pomarole, Grant Jordan, et al. “A Fistful of Bitcoins: Characterizing Payments Among Men with No Names.” *Communications of the ACM* 59, no. 4 (2016): 86–93. https://doi.org/10.1145/2896384.

Monero Project. “FCMP++ HF.” Milestone no. 1, monero-project/monero, GitHub. Last modified August 23, 2026. https://github.com/monero-project/monero/milestone/1.

Monero Project. “How to Prove a Payment Was Made.” May 31, 2020. https://www.getmonero.org/resources/user-guides/prove-payment.html.

Möser, Malte, Kyle Soska, Ethan Heilman, Kevin Lee, Henry Heffan, Shashvat Srivastava, Kyle Hogan, Jason Hennessey, Andrew Miller, Arvind Narayanan and Nicolas Christin. “An Empirical Analysis of Traceability in the Monero Blockchain.” Proceedings on Privacy Enhancing Technologies 2018, 3 (2018): 143–63. https://doi.org/10.1515/popets-2018-0025.

Nakamoto, Satoshi. *Bitcoin: A Peer-to-Peer Electronic Cash System*. 2008. https://bitcoin.org/bitcoin.pdf.

Nardelli, Matteo, Francesco De Sclavis, and Michela Iezzi. “A Hitchhiker’s Guide to Privacy-Preserving Digital Payment Systems: A Survey on Anonymity, Confidentiality, and Auditability.” *Distributed Ledger Technologies: Research and Practice*. Published ahead of print March 31, 2026. https://doi.org/10.1145/3801555.

Pocher, Nadia. “Distributed Ledger Technologies Between Anonymity and Transparency: AML/CFT Regulation of Cryptocurrency Ecosystems in the EU.” PhD diss., Università di Bologna, KU Leuven, and Universitat Autònoma de Barcelona, 2023. https://doi.org/10.48676/unibo/amsdottorato/10659.

Pocher, Nadia. “Obfuscation and Traceability.” In *Crypto-Asset Ecosystems and the EU Anti-Money Laundering Framework: Law and Technology Perspectives*. Springer, 2025. https://doi.org/10.1007/978-3-031-94698-1_4.

Pocher, Nadia. “Traceability of Crypto-Asset Transfers Under the New EU AML/CFT Regime: The Crypto Travel Rule Between Challenges and Open Issues.” In *A Research Agenda for Financial Law and Regulation*, edited by Joseph Lee and Aline Darbellay. Edward Elgar Publishing, 2025. https://doi.org/10.4337/9781803929996.00017.

Roussos, Manos. “Anti-Money Laundering in the Crypto-Market: Will the MiCA Regulation Effectively Support the European AML/CFT Objectives?” *Law and Financial Markets Review* 19, no. 1 (2026): 1–24. https://doi.org/10.1080/17521440.2026.2626875.

SerHack. *Mastering Monero: The Future of Private Transactions*. Guntherkorp, 2018. https://masteringmonero.com.

Stiehle, Fabian, Erik Daniel, and Florian Tschorsch. “Modeling the Block Verification Time of Zcash.” In *2021 IEEE European Symposium on Security and Privacy Workshops (EuroS&PW)*. IEEE, 2021. https://doi.org/10.1109/EuroSPW54576.2021.00049.

**Yazar Beyanı / *Author’s Declaration***

**Mali Destek / *Financial Support***

Yazar(lar), bu çalışmanın araştırılması, yazarlığı veya yayımlanması için herhangi bir finansal destek almadığını/alınmadığını beyan eder. / *The author(s) declare(s) that no financial support was received for the research, authorship, or publication of this study.*

**Yazar Katkıları / *Authors’ Contributions***

Bu çalışma, yazar(lar) tarafından hazırlanmış olup, tüm yazar(lar) çalışmaya asli katkı sağlamış ve makalenin son halini onaylamıştır. / *This study was prepared by the author(s). All author(s) contributed substantially to the work and approved the final version of the manuscript.*

**Çıkar Çatışması-Ortak Çıkar / *Declaration of Conflict of Interest-Common Interest***

Yazar(lar) tarafından herhangi bir çıkar çatışması veya ortak çıkar beyan edilmemiştir. / *No conflict of interest or common interest has been declared by the author(s).*

**Etik Kurul Onayı / *Ethics Committee Approval***

Çalışmanın herhangi bir etik kurul onayı veya özel bir izne ihtiyacı yoktur. / *This study does not require ethics committee approval or any special permission.*

**Araştırma ve Yayın Etiği / *Research and Publication Ethics***

Yazar(lar), çalışmanın tüm süreçlerinde derginin bilimsel, etik ve alıntı kurallarına uyduğunu, makalenin özgün olduğunu ve intihal yapılmadığını, verilerde herhangi bir tahrifat yapılmadığını, suç unsuru veya hukuka aykırı yöntem kullanılmadığını, üçüncü kişilerin telif haklarının ihlal edilmediğini, karşılaşılabilecek etik ihlallerde derginin ve editör kurulunun sorumlu olmadığını, ayrıca bu çalışmanın başka bir akademik yayın ortamında değerlendirilmediğini beyan eder. / *The author(s) declare(s) that they have complied with the journal’s scientific, ethical, and citation principles throughout all stages of the study; that the manuscript is original and not plagiarized; that no falsification of data has been made; that no unlawful method or material has been used; that no third-party copyrights have been infringed; that the journal and its editorial board bear no responsibility for any potential ethical violations; and that this study has not been submitted to or evaluated in any other academic publication.*

**Üretken Yapay Zekâ (ÜYZ) Kullanımı / *Use of Generative Artificial Intelligence (GenAI)***

Yazar, bu çalışmada ÜYZ’nin Dergi politikasına uygun şekilde; sınırlı ölçüde destekleyici bir araç (tashih amacını taşıyan dil bilgisi, yazım, imlâ ve anlatım kontrolü; özet çıkarma, atıf stili düzenleme ve yapısal öneriler, literatür taraması için anahtar kavramların belirlenmesi) olarak kullanıldığını beyan etmiştir. / *The author has declared that, in accordance with the Journal's policy, GenAI was used to a limited extent as a supportive tool (grammar, spelling and expression checks aimed at editing; summarization, citation style formatting and structural recommendations; identification of key concepts fort he literature review).*